%% file: main.tex
\documentclass[aps, prl, floatfix, nopacs, twocolumn,showkeys, preprintnumbers, nofootinbib, superscriptaddress]{revtex4-2}
\usepackage[utf8]{inputenc}
\usepackage[sort&compress]{natbib}
\usepackage{ulem}
\usepackage{overpic}
\usepackage{bm}
\usepackage{amssymb,amsbsy,amsmath,amsfonts}
\usepackage{graphicx}
\usepackage{float}
\usepackage{color}
\usepackage{booktabs}
\usepackage{makecell}
\usepackage{rotating}
\usepackage{srcltx}
\usepackage{slashed}
\usepackage{times}
\usepackage{graphicx}
\usepackage{multirow}
\usepackage{verbatim}
\usepackage{hyperref}
\usepackage{tabularx}
\usepackage[T1]{fontenc}
\usepackage[utf8]{inputenc}  

\DeclareUnicodeCharacter{3002}{HEREHEREHERE}

\begin{document}

\title{Model-Independent Reconstruction of the Proton-Proton Source Function \\ via Regularized Inversion}

\author{Ao-Sheng Xiong}
\affiliation{School of Nuclear Science and Technology, Lanzhou University, Lanzhou 730000, China}

\author{Qi-Wei Yuan}
\affiliation{School of Nuclear Science and Technology, Lanzhou University, Lanzhou 730000, China}

\author{Duo-Lun Ge}
\affiliation{School of Physics, Beihang University, Beijing 102206, China}

\author{Ming-Zhu Liu}
\email[Corresponding author: ]{liumz@lzu.edu.cn}
\affiliation{School of Nuclear Science and Technology, Lanzhou University, Lanzhou 730000, China}
\affiliation{Frontiers Science Center for Rare Isotopes, Lanzhou University, Lanzhou 730000, China}

\author{Fu-Sheng Yu}
\email[Corresponding author: ]{yufsh@lzu.edu.cn}
\affiliation{School of Nuclear Science and Technology, Lanzhou University, Lanzhou 730000, China}
\affiliation{Frontiers Science Center for Rare Isotopes, Lanzhou University, Lanzhou 730000, China}

\author{Zhi-Wei Liu}
\email[Corresponding author: ]{liuzhw@szu.edu.cn}
\affiliation{Institute for Advanced Study in Nuclear Energy \& Safety, College of Physics and Optoelectronic Engineering, Shenzhen University, Shenzhen 518060, China}
\affiliation{Shenzhen Key Laboratory of Nuclear and Radiation Safety, Shenzhen 518060, China}

\author{Li-Sheng Geng}
\email[Corresponding author: ]{lisheng.geng@buaa.edu.cn}
\affiliation{School of Physics, Beihang University, Beijing 102206, China}
\affiliation{
Sino-French Carbon Neutrality Research Center, \'Ecole Centrale de P\'ekin/School
of General Engineering, Beihang University, 
Beijing 100191, China}
\affiliation{Peng Huanwu Collaborative Center for Research and Education, Beihang University, Beijing 100191, China}
\affiliation{Southern Center for Nuclear-Science Theory (SCNT), Institute of Modern Physics, Chinese Academy of Sciences, Huizhou 516000, China}

\input{0-Abstract}
\maketitle
\input{1-Introduction}
\input{2-Framework}

\input{3-Numerical_results}
\input{4-Conclusion}

\input{5-Acknowledgments}

\bibliography{sample.bib}

\end{document}

%% file: 0-Abstract.tex
\begin{abstract} 

Femtoscopy offers a unique gateway to hadron--hadron interactions beyond the reach of conventional scattering experiments.  Its full potential, however, remains constrained by a long-standing obstacle: the particle emission source is a priori unknown, forcing analyses to rely on parametric ans\"atze whose shape uncertainties are difficult to control. Here we remove this model dependence by solving the inverse problem of the Koonin--Pratt equation, reconstructing effective proton--proton source functions directly from measured correlation functions through Tikhonov regularization, without imposing any analytic source shape. Applied to ALICE measurements in $pp$ collisions at $\sqrt{s}=0.9$, $7$, and $13$~TeV and in Pb--Pb collisions at $\sqrt{s_{\mathrm{NN}}}=5.02$~TeV, our reconstruction maps the source evolution across collision energy, system, and centrality.  The sources in $pp$ collisions broaden with increasing collision energy, whereas those in Pb--Pb collisions peak at larger separations.  From central to peripheral Pb--Pb collisions, the peak shifts inward and the non-Gaussian tail becomes more pronounced. Despite these departures from Gaussian shape, Gaussian sources still describe the measured correlations at current precision. By turning the emission profile from an assumed input into a quantity constrained by data, this work provides an empirical benchmark for assessing source-shape uncertainties in the femtoscopic extraction of hadron--hadron interactions.

% Applied to ALICE measurements in $pp$ collisions at $\sqrt{s}=0.9$, $7$, and $13$~TeV and in Pb--Pb collisions at $\sqrt{s_{\mathrm{NN}}}=5.02$~TeV, our reconstruction maps the source evolution across collision energy, system, and centrality. The reconstructed $pp$ profiles broaden with increasing $\sqrt{s}$, while in Pb--Pb collisions the source maximum shifts toward smaller pair separations and the non-Gaussian tail becomes more pronounced as collisions become more peripheral. Relative to their $pp$ counterparts, the Pb--Pb sources peak at larger separations and exhibit broader dominant components, most prominently in central events. Correlation functions refolded from the reconstructed sources improve the local agreement with the data relative to Gaussian-source references, although Gaussian parametrizations remain adequate at current experimental precision.  By converting the emission source from an assumed input into a measured quantity, this work establishes a data-driven benchmark for source-shape uncertainties and provides a ``source-known'' basis for improving constraints on poorly constrained hadron--hadron interactions from correlation measurements.

%The reconstructed source further reproduces the low-momentum p--$\Lambda$ enhancement without refitting, demonstrating genuine cross-channel predictive power.

\end{abstract}

%% file: 1-Introduction.tex
\section{Introduction}

Hadron--hadron interactions underpin some of the most pressing open questions in strong-interaction physics, from the spectrum of exotic hadronic states and few-body dynamics to the behavior of hyperons in dense nuclear matter~\cite{Epelbaum:2008ga,Oertel:2016bki,Guo:2017jvc,Hammer:2019poc}.  For short-lived or rarely produced hadrons, including hyperons, charmed hadrons, and exotic candidates alike, direct scattering measurements remain out of reach because suitable beams and targets cannot be prepared. Femtoscopy circumvents this limitation by accessing the final-state interaction through momentum correlations of particles emitted in high-energy collisions~\cite{Lisa:2005dd,STAR:2015kha,Fabbietti:2020bfg,ALICE:2020mfd,ALICE:2021cpv,Liu:2024uxn,STAR:2025jwe,Si:2025eou}.  Experimentally, the physical  observable in femtoscopy is  two-particle correlation function (CF) $C(k)$. Theoretically this observable is related to the emission source through the Koonin--Pratt (KP) equation~\cite{Koonin:1977fh,Pratt:1990zq,Bauer:1992ffu}:
\begin{equation}
C(k)=\int_0^\infty dr\,\mathcal{S}(r)\left|\Psi^{(-)}(r,k)\right|^2\,,
\label{KP_formula}
\end{equation}
where $k$ and $r$ denote the relative momentum and separation in the pair rest frame.  The radial source $\mathcal{S}(r)$ describes the distribution of pair separations, with the spherical measure absorbed, while $\Psi^{(-)}(r,k)$ encodes the strong and Coulomb interactions and quantum statistics, with angular and spin averages understood throughout. Eq.~\eqref{KP_formula} makes clear that $C(k)$ entangles the interaction with the source: a controlled determination of $\mathcal{S}(r)$ is a prerequisite for using measured correlations to  distinguish non-perturbative effects, such as coupled-channel effects and the dressing of bare states~\cite{Haidenbauer:2018jvl,Kamiya:2019uiw,ALICE:2021njx,Liu:2023uly,Ikeno:2023ojl,Albaladejo:2023pzq,Molina:2023jov,Yan:2024aap,Shen:2025qpj,Epelbaum:2025aan,Liu:2026kpq,Shi:2026hwn}.

The Achilles' heel of this program is that $\mathcal{S}(r)$ is \textit{a priori} unknown. Traditional analyses rely on parametric ans\"atze, most commonly the Gaussian form~\cite{ALICE:2020ibs,ALICE:2023sjd}, introducing a dependence on the assumed source shape. Resonance decays can generate extended non-Gaussian tails, while collective expansion further modifies the emission profile~\cite{Wiedemann:1996ig,Kisiel:2006is}. Neglecting such structures may bias the extracted interaction parameters, particularly when the interaction itself is poorly constrained.  Although Gaussian parametrizations prove adequate at current experimental precision, quantifying their shape dependence is indispensable for the precision era of interaction studies. A controlled, data-driven source reconstruction is therefore not merely desirable but a necessary benchmark for femtoscopy as a precision probe of the strong interaction.

% Reconstructing $\mathcal{S}(r)$ directly from experimental $C(k)$ data constitutes an inverse problem. Early progress was made by Brown and Danielewicz through the imaging technique~\cite{Brown:1997ku,Brown:1997sn}, and subsequent work employed iterative Bayesian deblurring methods~\cite{Nzabahimana:2023tab,Tam:2025mkk}. More recently, artificial neural networks (ANNs) have been applied to extract the p--p source from ALICE data~\cite{Wang:2024bpl}. 

Reconstructing $\mathcal{S}(r)$ from measured correlations constitutes an inverse problem, previously addressed through source imaging~\cite{Brown:1997ku,Brown:1997sn}, iterative deblurring~\cite{Nzabahimana:2023tab,Tam:2025mkk,Zhang:2026zkx}, and artificial neural networks (ANNs)~\cite{Wang:2024bpl}. Its central difficulty is ill-posedness: finite kinematic resolution leaves components of the source weakly constrained, and direct inversion amplifies experimental noise. In Ref.~\cite{Xiong:2025bmd}, we developed and validated a Tikhonov-regularized reconstruction in a controlled toy-model setting. The method formulates the inversion as a variational problem that balances data fidelity against source regularity, suppressing noise-amplifying modes without prescribing any analytic source shape, and its explicit objective functional and parameter-selection criterion render the stability and regularization dependence fully transparent.

Here we bring this framework to experimental data for the first time, focusing on proton--proton correlations. The nucleon--nucleon interaction is among the most precisely constrained in hadron-hadron interactions~\cite{Stoks:1994wp,Wiringa:1994wb,Entem:2003ft,Epelbaum:2014efa,Lu:2021gsb}, so the kernel $\left|\Psi^{(-)}(r,k)\right|^2$ can be computed reliably and $\mathcal{S}(r)$ remains the only unknown in Eq.~\eqref{KP_formula}. High-quality ALICE measurements in $pp$ collisions at $\sqrt{s}=0.9$, $7$, and $13$~TeV~\cite{Tomassini:2024mrc,ALICE:2018ysd,ALICE:2020ibs} and in Pb--Pb collisions at $\sqrt{s_{\mathrm{NN}}}=5.02$~TeV in the 0--10\%, 10--30\%, and 30--50\% centrality classes~\cite{ALICE:2025wuy} thus provide an ideal testing ground for a model-independent inversion.

In this Letter, we report the first model-independent reconstruction of effective p--p sources from experimental correlation data and trace their evolution with collision energy, system, and centrality. In $pp$ collisions, the reconstructed profiles broaden with increasing $\sqrt{s}$; in Pb--Pb collisions, the sources shift to larger characteristic separations, and their centrality evolution reveals a systematic shape hierarchy: the most central source is nearly Gaussian, whereas peripheral sources become more compact and develop pronounced non-Gaussian tails. Independent cross-checks corroborate these findings: the $7$~TeV profile is consistent with the ANN reconstruction; the Pb–Pb profiles agree qualitatively with EPOS4HQ~\cite{Pierog:2013ria, Werner:2023jps, Zhao:2024ecc,Zhang:2026zkx} across the three centrality classes after correction for pair dilution. Supported by these cross-checks, the reconstructed p--p profiles provide a data-driven benchmark for assessing the source-shape assumptions that enter femtoscopic studies of hadron--hadron interactions.

% The p--p channel is uniquely suited as a benchmark. The nucleon--nucleon interaction is among the most precisely constrained in nuclear physics~\cite{Reid:1968sq,Wiringa:1994wb}, allowing the relative wave function to be computed with minimal uncertainty. High-quality ALICE correlation data exist for p--p collisions at $\sqrt{s}=7\,\mathrm{TeV}$ and for Pb--Pb collisions at $\sqrt{s_{\mathrm{NN}}}=5.02\,\mathrm{TeV}$ in three centrality classes~\cite{ALICE:2018ysd,ALICE:2025wuy}. Consequently, the source function emerges as the sole unknown in Eq.~(\ref{KP_formula}), providing an ideal testing ground for inverse-problem techniques.

% In this Letter, we apply Tikhonov-regularized inversion to these data and establish three principal results. First, the reconstructed source in p--p collision exhibits a pronounced non-Gaussian tail. Second, across Pb--Pb centralities, we identify a systematic source-size dependence: larger fireballs approach a Gaussian profile, whereas smaller sources develop increasingly prominent non-Gaussian halos, a manifestation of the core--halo emission structure driven by short-lived baryonic resonances. Third, the extracted p--p source successfully predicts the p--$\Lambda$ correlation measured by ALICE without additional tuning, validating the ``source-known'' paradigm. These findings provide a data-driven benchmark for source functions and lay the groundwork for extending model-independent reconstruction to other hadronic systems, including those where the interaction itself remains to be determined.

%% file: 2-Framework.tex
\section{Theoretical framework}

We compute the KP kernel from the p--p relative wave function $\Psi^{(-)}(r,k)$, obtained by solving the Schr\"odinger equation with both Reid93 potential ~\cite{Stoks:1994wp} and Argonne $v_{18}$ (AV18) potential~\cite{Wiringa:1994wb}. With the interaction thus fixed, the effective source $\mathcal{S}(r)$ remains the sole unknown to be reconstructed from the CFs. Discretizing Eq.~\eqref{KP_formula} on radial points $r_i$ with spacing $\Delta r$ and measured momentum points $k_j$ yields
\begin{equation}
\boldsymbol{C}^{\epsilon}=K\boldsymbol{S}+\boldsymbol{\epsilon}\,,
\label{eq:discrete_KP}
\end{equation}
where $S_i=\mathcal{S}(r_i)$, $C_j^\epsilon$ denotes the measured correlation at $k_j$, and $\boldsymbol{\epsilon}$ is the experimental error vector. With rectangular quadrature, the kernel matrix reads
\begin{equation}
K_{ji}=\Delta r\,\left|\Psi^{(-)}(r_i,k_j)\right|^2\,.
\label{eq:kernel_matrix}
\end{equation}

Source reconstruction from Eq.~\eqref{eq:discrete_KP} is an ill-posed inverse problem, suffering from both nonuniqueness and instability~\cite{Xiong:2025bmd}. A finite set of correlation measurements cannot uniquely determine an unrestricted continuous source function; moreover, the small singular values of $K$ amplify experimental noise, so that even minor perturbations in $\boldsymbol{C}^{\epsilon}$ induce large, spurious oscillations in $\boldsymbol{S}$. Tikhonov regularization controls both difficulties~\cite{Xiong:2022uwj,Zheng:2026zve,Xiong:2025obq,Ling:2025olz,Yu:2026uuf}:
\begin{equation}
\boldsymbol{S}_{\alpha}^{\epsilon} = \arg\min_{\boldsymbol{S}} \left\{ \left\| K\boldsymbol{S} - \boldsymbol{C}^{\epsilon} \right\|_2^2 + \alpha\, \Omega[\boldsymbol{S}] \right\}\,,\qquad \alpha>0\,.
\label{eq:Tikhonov_functional}
\end{equation}
Here $\|\cdot\|_2$ denotes the Euclidean norm. The residual term quantifies the mismatch between the calculated correlations $K\boldsymbol{S}$ and the data $\boldsymbol{C}^{\epsilon}$, while the penalty  $\Omega[\boldsymbol{S}]$ suppresses rapid radial variations of the source. The regularization parameter $\alpha$ sets the relative weight of the two, balancing fidelity to the data against source regularity.

We take $\Omega[\boldsymbol{S}]=\|L\boldsymbol{S}\|_2^2$ with $L$ a weighted first-difference operator,
\begin{equation}
\begin{aligned}
L&=WL_1\,,\qquad
W_{ii}=\exp\left[\beta\left(\frac{i-1}{n-1}\right)^2\right]\,,\\
(L_1\boldsymbol{S})_i&=S_i-S_{i+1}\,,\qquad i=1,\ldots,n-1\,,
\end{aligned}
\label{eq:weighted_regularization}
\end{equation}
where $n$ is the number of radial grid points. The operator $L_1$ penalizes differences between neighboring source values, and the diagonal weight $W$ enforces stronger smoothing in the weakly constrained large-$r$ region. For $\beta=0$ the standard first-difference penalty is recovered. We set $\beta=\alpha$ for all data sets, leaving a single regularization parameter and obviating any independent tuning of the radial weighting. Homogeneous endpoint conditions, $\mathcal{S}(r_0)=\mathcal{S}(r_{\max})=0$, are imposed; normalization and nonnegativity are not enforced during the inversion but are verified a posteriori.

We use $C(0)=0$ as an additional input to the inversion, motivated by Coulomb suppression of the genuine p--p correlation at zero relative momentum. With this augmented input and the chosen penalty, the minimizer of Eq.~\eqref{eq:Tikhonov_functional} satisfies the normal equation
\begin{equation}
\left(K^{\mathsf{T}}K+\alpha L^{\mathsf{T}}L\right)\boldsymbol{S}_\alpha^\epsilon=K^{\mathsf{T}}\boldsymbol{C}^{\epsilon}\,.
\label{eq:Tikhonov_normal}
\end{equation}
For any fixed $\alpha>0$, the penalty together with the endpoint conditions renders the objective strictly convex, so that the finite-resolution ambiguity is resolved by selecting a unique regularized solution on the chosen grid. Provided the measured CF encodes the dominant source structures, the regularized solution converges to the underlying source as the momentum sampling becomes denser and the experimental precision improves~\cite{Xiong:2025bmd}. Regularization also guarantees stability: it acts as a spectral filter that suppresses the poorly constrained modes associated with small generalized singular values. The leading modes, firmly constrained by the data, carry the dominant source structure, whereas the noise-sensitive modes govern only fine details; suppressing the latter eliminates spurious oscillations while retaining the principal source features, even at limited momentum sampling.

\begin{figure*}[htbp]
    \centering
    \setlength{\parskip}{0pt}
    \begin{minipage}[b]{0.3\textwidth}
        \centering
        \includegraphics[trim={25mm 65mm 25mm 75mm},clip,width=\linewidth]{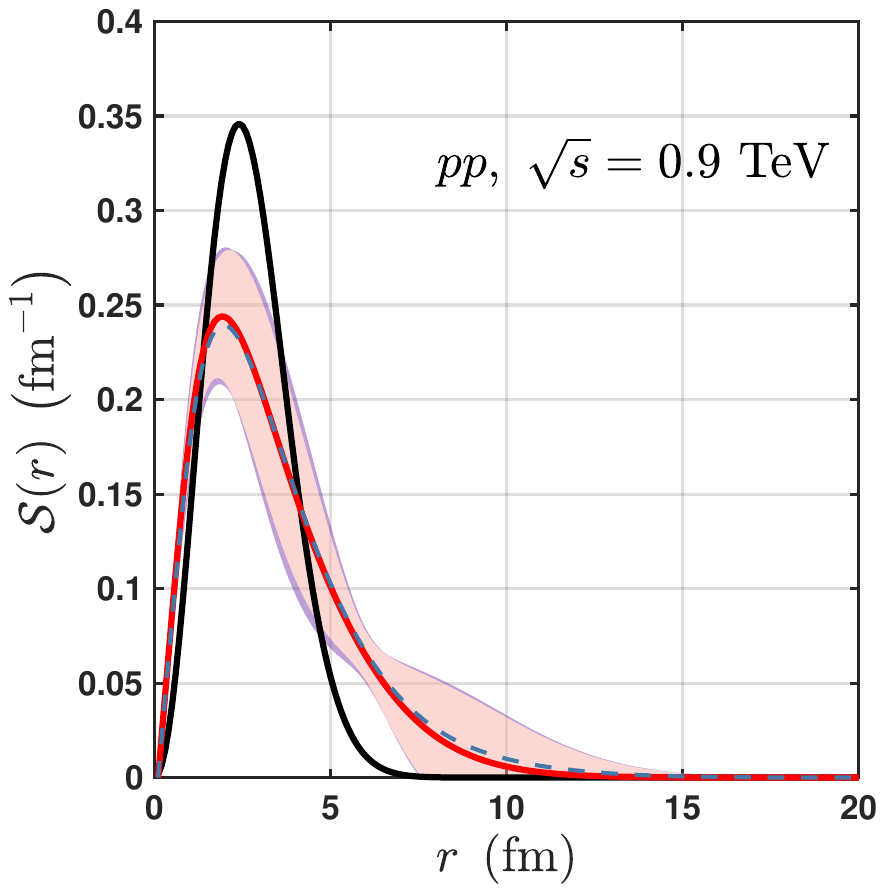}
        \par\nointerlineskip\vspace{1pt}
        {\small (a)\par}
    \end{minipage}\hspace{0.01\textwidth}%
    \begin{minipage}[b]{0.3\textwidth}
        \centering
        \includegraphics[trim={25mm 65mm 25mm 75mm},clip,width=\linewidth]{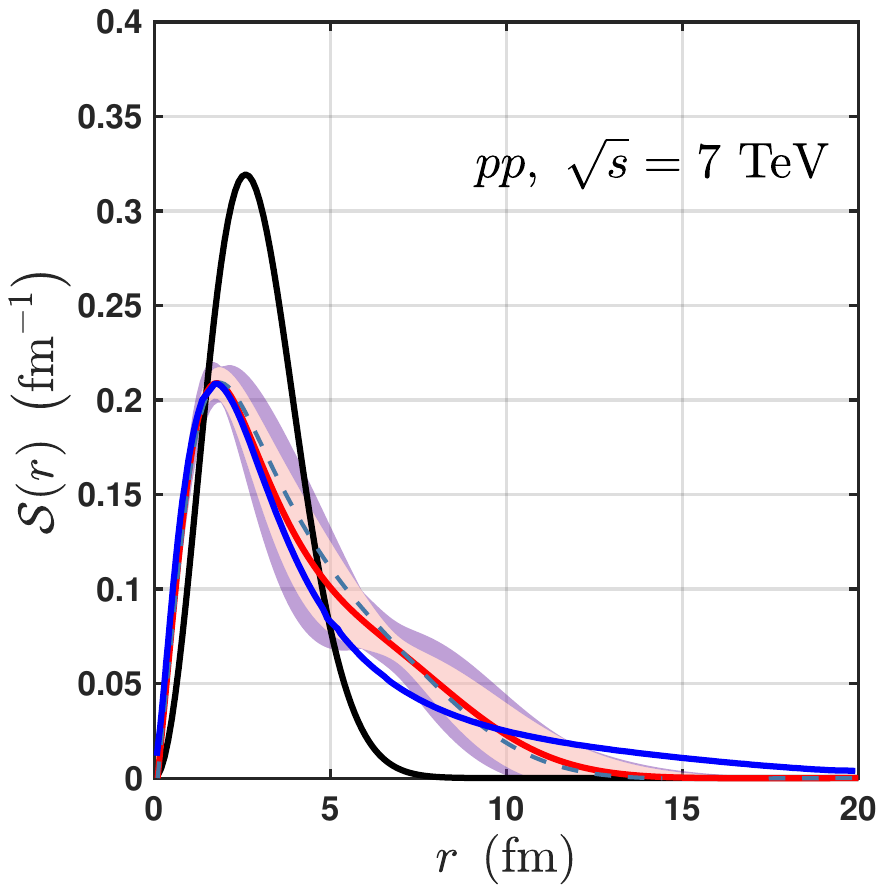}
        \par\nointerlineskip\vspace{1pt}
        {\small (b)\par}
    \end{minipage}\hspace{0.01\textwidth}%
    \begin{minipage}[b]{0.3\textwidth}
        \centering
        \includegraphics[trim={25mm 65mm 25mm 75mm},clip,width=\linewidth]{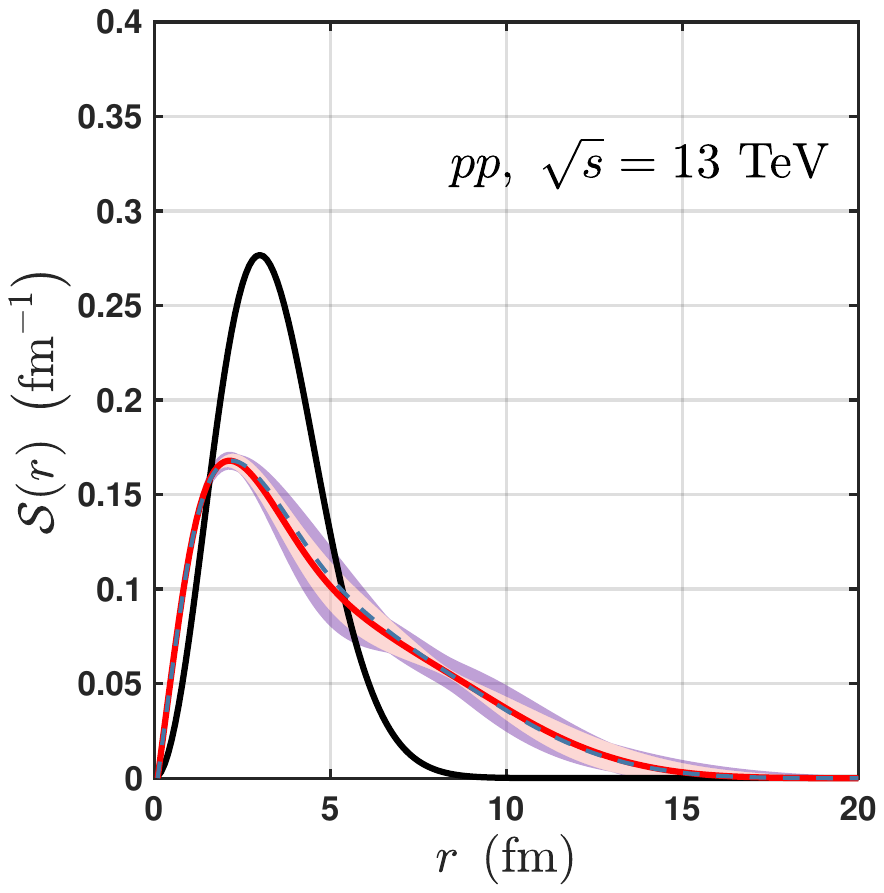}
        \par\nointerlineskip\vspace{1pt}
        {\small (c)\par}
    \end{minipage}

    \par\nointerlineskip\vspace{0.5mm}

    \begin{minipage}[b]{0.3\textwidth}
        \centering
        \includegraphics[trim={25mm 65mm 25mm 75mm},clip,width=\linewidth]{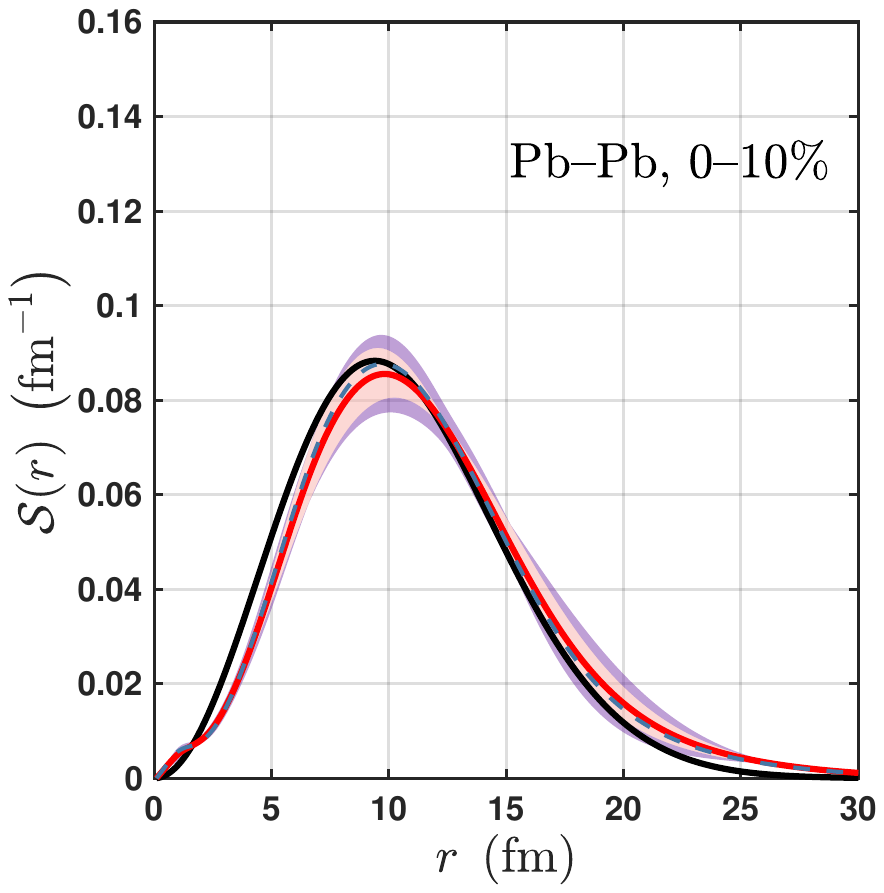}
        \par\nointerlineskip\vspace{1pt}
        {\small (d)\par}
    \end{minipage}\hspace{0.01\textwidth}%
    \begin{minipage}[b]{0.3\textwidth}
        \centering
        \includegraphics[trim={25mm 65mm 25mm 75mm},clip,width=\linewidth]{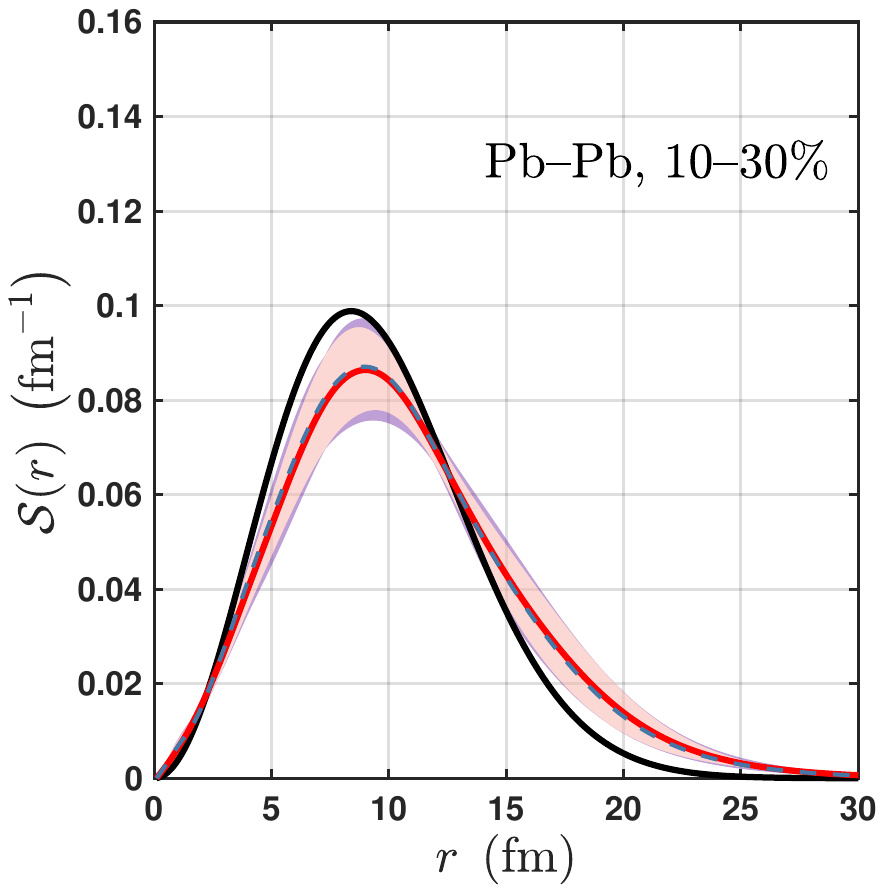}
        \par\nointerlineskip\vspace{1pt}
        {\small (e)\par}
    \end{minipage}\hspace{0.01\textwidth}%
    \begin{minipage}[b]{0.3\textwidth}
        \centering
        \includegraphics[trim={25mm 65mm 25mm 75mm},clip,width=\linewidth]{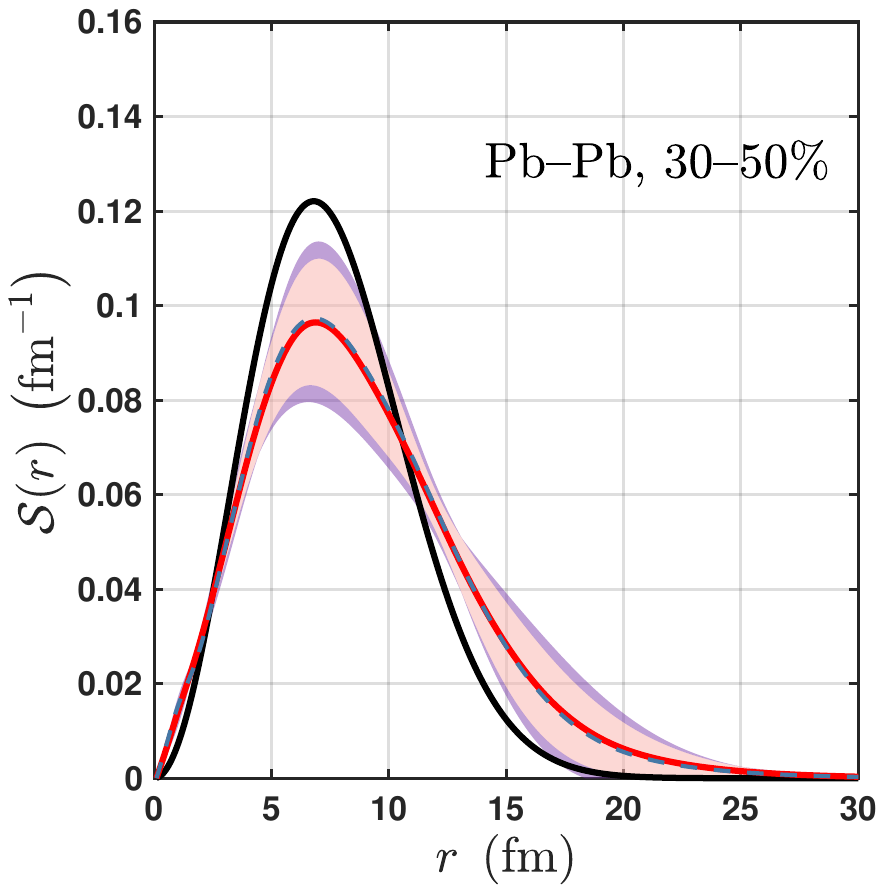}
        \par\nointerlineskip\vspace{1pt}
        {\small (f)\par}
    \end{minipage}
    \caption{Effective radial p--p source functions in $pp$ collisions at $\sqrt{s}=0.9$, $7$, and $13$~TeV [panels (a)--(c)] and in Pb--Pb collisions at $\sqrt{s_{\mathrm{NN}}}=5.02$~TeV for the 0--10\%, 10--30\%, and 30--50\% centrality classes [panels (d)--(f)]. Solid red curves show the Tikhonov reconstructions with the Reid93 kernel~\cite{Stoks:1994wp}. Red bands indicate their $1\sigma$ bootstrap statistical uncertainties and outer purple bands their systematic uncertainties. Dashed blue curves show the central values of the AV18 reconstructions~\cite{Wiringa:1994wb}. Solid black curves show Gaussian reference sources with radii  obtained by fitting the measured p--p correlations with the Reid93 kernel. The fitted radii in panels (a)--(f) are $1.19$, $1.30$, $1.49$, $4.70$, $4.21$, and $3.39$~fm, respectively. The solid blue curve in (b) shows the independent ANN reconstruction~\cite{Wang:2024bpl}.}
    \label{fig:source_evolution}
\end{figure*}

The reconstructed source depends only weakly on $\alpha$ over a broad range. Because $L$ itself depends on $\alpha$, we determine the regularization parameter with the quasi-optimality criterion~\cite{Xiong:2022uwj,Zheng:2026zve} instead of the L-curve prescription of Ref.~\cite{Xiong:2025bmd}:
\begin{equation}
\alpha_{\mathrm{opt}}=\arg\min_{\alpha>0}\left\|\alpha\frac{d\boldsymbol{S}_\alpha^\epsilon}{d\alpha}\right\|_2\,.
\label{eq:quasi_optimality}
\end{equation}
This criterion minimizes the sensitivity of the reconstruction to fractional variations of $\alpha$, with the derivative evaluated along the line $\beta=\alpha$. The same selection rule is applied uniformly to all data sets, without case-by-case tuning.

\begin{figure*}[htbp]
    \centering
    \setlength{\parskip}{0pt}
    \begin{minipage}[b]{0.3\textwidth}
        \centering
        \includegraphics[trim={25mm 65mm 25mm 75mm},clip,width=\linewidth]{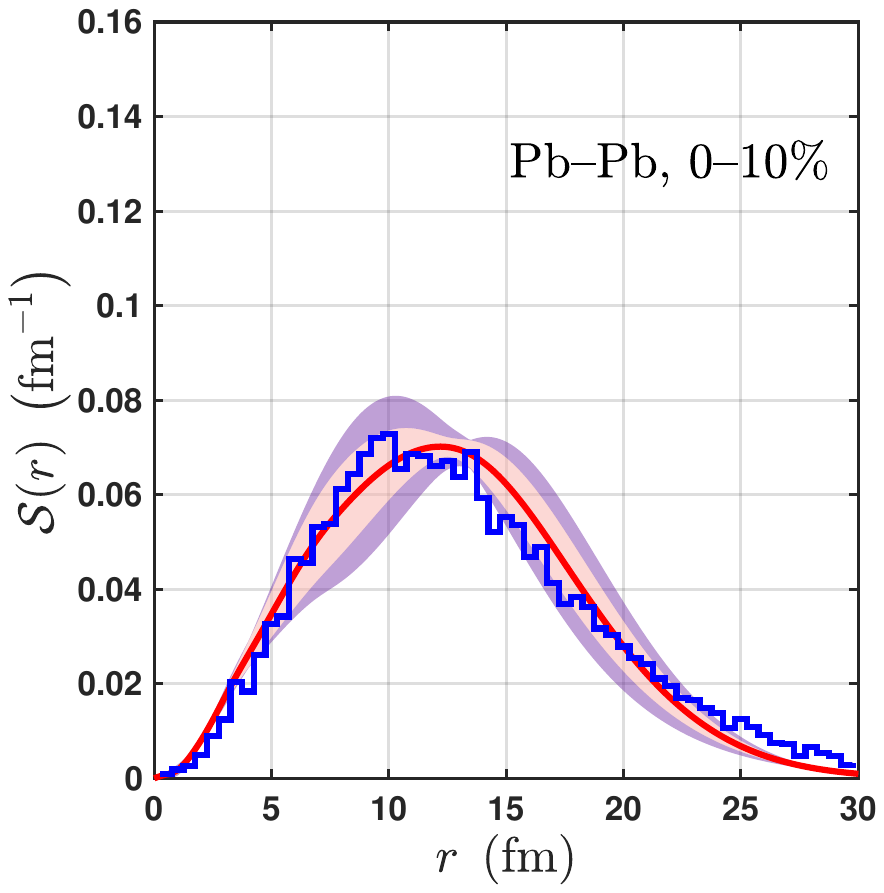}
        \par\nointerlineskip\vspace{1pt}
        {\small (a)\par}
    \end{minipage}\hspace{0.01\textwidth}%
    \begin{minipage}[b]{0.3\textwidth}
        \centering
        \includegraphics[trim={25mm 65mm 25mm 75mm},clip,width=\linewidth]{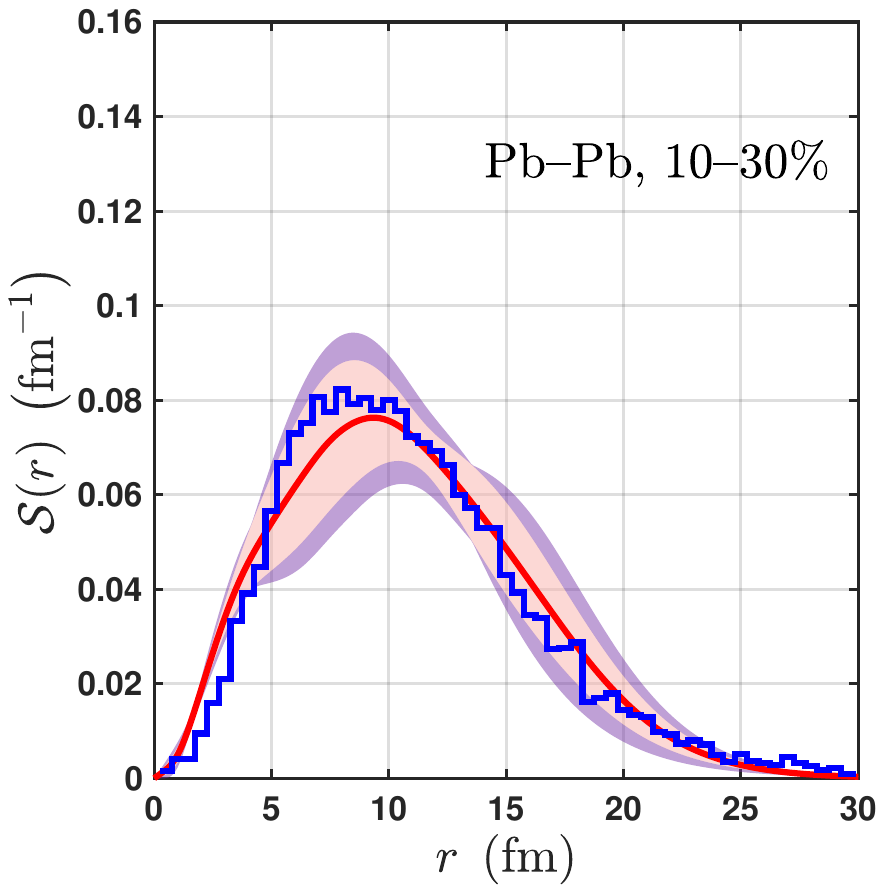}
        \par\nointerlineskip\vspace{1pt}
        {\small (b)\par}
    \end{minipage}\hspace{0.01\textwidth}%
    \begin{minipage}[b]{0.3\textwidth}
        \centering
        \includegraphics[trim={25mm 65mm 25mm 75mm},clip,width=\linewidth]{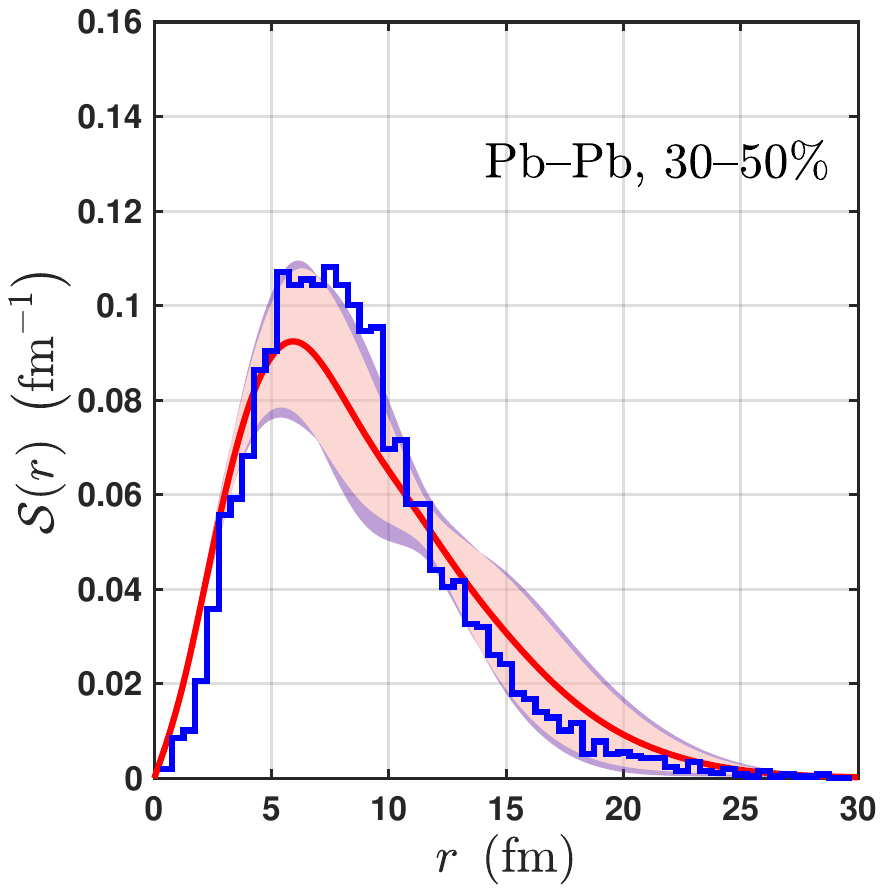}
        \par\nointerlineskip\vspace{1pt}
        {\small (c)\par}
    \end{minipage}
    \caption{Radial p--p sources in Pb--Pb collisions at $\sqrt{s_{\mathrm{NN}}}=5.02$~TeV for (a) 0--10\%, (b) 10--30\%, and (c) 30--50\% centrality. Red curves show the Tikhonov reconstructions. Before inversion, we correct the correlations measured at $1.5<m_T<1.6$~GeV/$c^2$ for pair dilution using the estimated genuine-pair fractions.  Blue histograms show the radial proton-pair separation distributions from EPOS4HQ.}
        \label{fig:Pythia_decay_sources}
\end{figure*}

%% file: 3-Numerical_results.tex
\section{Numerical Results}

We examine how the reconstructed p--p sources evolve with collision energy in $pp$ collisions and with centrality in Pb--Pb collisions. We obtain the profiles in Fig.~\ref{fig:source_evolution} by directly inverting the measured CFs. Because this inversion does not separately account for pair dilution or the residual feed-down contribution, we interpret the profiles as effective sources. For the Reid93 reconstructions in panels (a)--(f), the values of $\alpha_{\mathrm{opt}}$ are $21.4$, $18.9$, $11.7$, $5.3$, $6.0$, and $6.3$, respectively. We estimate the statistical uncertainties by bootstrap resampling. The systematic uncertainties, estimated from the change in the reconstructed source after refolding and reinversion at fixed $\alpha$~\cite{Xiong:2022uwj,Zheng:2026zve}, are generally smaller. Replacing Reid93 with the AV18 potential  yields nearly identical source profiles in all six samples. The two potentials give similar wave functions that differ chiefly at short range~\cite{Wang:2024bpl}, where the radial measure $r^2\,dr$ suppresses the contribution of these differences to the KP integral~\cite{ALICE:2026tqh}.

Panels (a)--(c) of Fig.~\ref{fig:source_evolution} compare the p--p sources reconstructed in $pp$ collisions at $\sqrt{s}=0.9$, $7$, and $13$~TeV. The profiles broaden systematically across the three samples: relative to their Gaussian references, they develop lower maxima and markedly slower large-$r$ falloffs, with a non-Gaussian extension already discernible at $\sqrt{s}=0.9$~TeV. At $\sqrt{s}=7$~TeV, the reconstruction agrees qualitatively with the independent ANN result of Ref.~\cite{Wang:2024bpl}, deviating only in the far tail. In a space-time picture, this broadening is consistent with the growth of particle production toward higher $\sqrt{s}$: a larger multiplicity prolongs the decoupling stage and enlarges the emission volume, while the rising yield of short-lived baryonic resonances supplies additional protons at displaced decay vertices, populating the large-$r$ region~\cite{ALICE:2020ibs,Wiedemann:1996ig}. The lower maxima and slower falloffs are therefore consistent with a redistribution of emission strength from a compact core toward an extended component.

Turning to Pb--Pb collisions, panels (d)--(f) of Fig.~\ref{fig:source_evolution} compare the 0--10\%, 10--30\%, and 30--50\% centrality classes at $\sqrt{s_{\mathrm{NN}}}=5.02$~TeV in the common interval $1.5<m_T<1.6$~GeV/$c^2$. The most central source lies closest to its Gaussian reference. Toward more peripheral collisions, the peak shifts to smaller $r$, while the excess over the corresponding Gaussian grows at intermediate and large $r$. This pattern admits a natural core--corona interpretation~\cite{Werner:2007bf}. In central collisions, emission is dominated by a large, long-lived thermalized core with a broad, nearly Gaussian homogeneity region. Toward peripheral collisions, the core shrinks and the system decouples earlier, allowing surface emission and protons from displaced resonance decays to contribute a larger fraction of the yield. The resonance-fed tail can thus become more prominent as the core contracts~\cite{Kisiel:2006is,Yuan:2026tne}.

Furthermore, we treat the residual feed-down contribution as momentum independent and correct the Pb--Pb data for pair dilution before repeating the Tikhonov inversion. We divide the deviation of the measured correlation function from unity, $C_{\mathrm{meas}}-1$, by the estimated genuine-pair fraction $\lambda_{\mathrm{gen}}$ (0.73, 0.76, and 0.79 for the three centrality classes, respectively)~\cite{ALICE:2025wuy}. To cross-check the reconstructed $p$--$p$ source, we simulate Pb--Pb collisions at $\sqrt{s_{\mathrm{NN}}}=5.02~\mathrm{TeV}$ with EPOS4HQ~\cite{Pierog:2013ria, Werner:2023jps, Zhao:2024ecc}. The model describes the dense core with hydrodynamics, the dilute corona with string fragmentation, and the subsequent hadronic evolution with UrQMD. We apply the same event and pair selection criteria as ALICE~\cite{ALICE:2025wuy}, selecting proton pairs with $1.5<m_{\mathrm{T}}<1.6~\mathrm{GeV}/c^2$ in the 0--10\%, 10--30\%, and 30--50\% centrality classes. For each selected same-event pair, we use the space-time coordinates of the two protons at their respective freeze-out points to determine their spatial separation $r$ in the pair rest frame. In each centrality class, the radial source function is the normalized distribution of these separations, $\mathcal{S}(r)=(1/N_{\mathrm{pair}})\,\mathrm{d}N_{\mathrm{pair}}/\mathrm{d}r$. As shown in Fig.~\ref{fig:Pythia_decay_sources}, the resulting profiles agree qualitatively with the EPOS4HQ distributions in all three classes. In particular, both exhibit a shift of the source maximum toward smaller pair separations from central to peripheral collisions.

\begin{figure*}[htbp]
    \centering
    \setlength{\parskip}{0pt}
    \begin{minipage}[b]{0.3\textwidth}
        \centering
        \includegraphics[trim={25mm 65mm 25mm 75mm},clip,width=\linewidth]{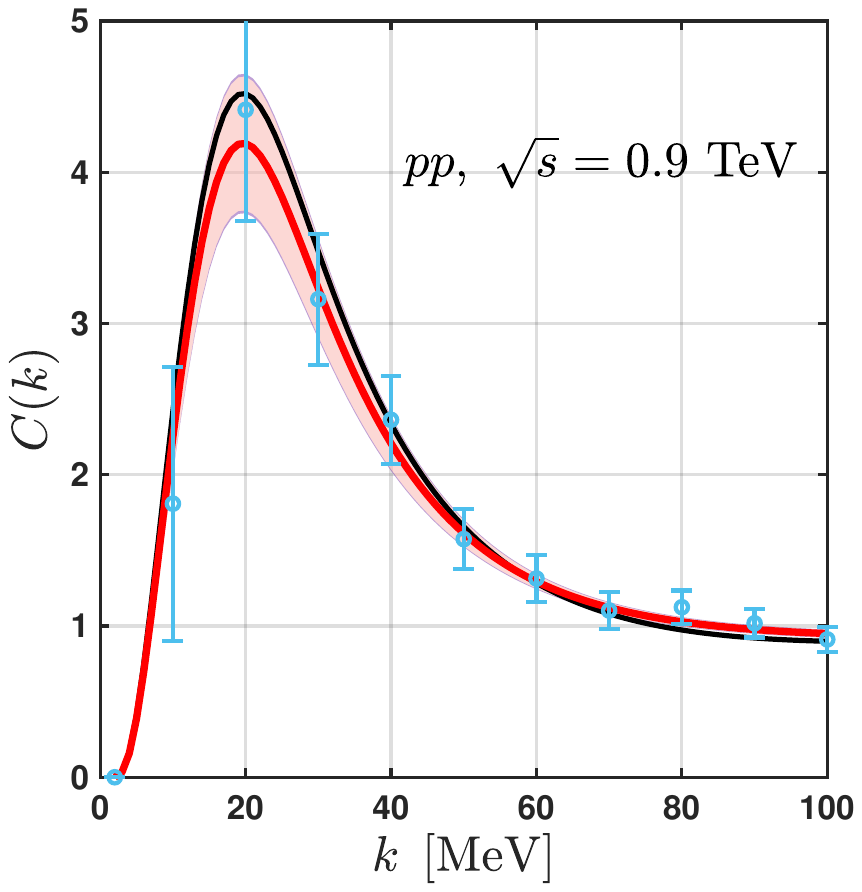}
        \par\nointerlineskip\vspace{1pt}
        {\small (a)\par}
    \end{minipage}\hspace{0.01\textwidth}%
    \begin{minipage}[b]{0.3\textwidth}
        \centering
        \includegraphics[trim={25mm 65mm 25mm 75mm},clip,width=\linewidth]{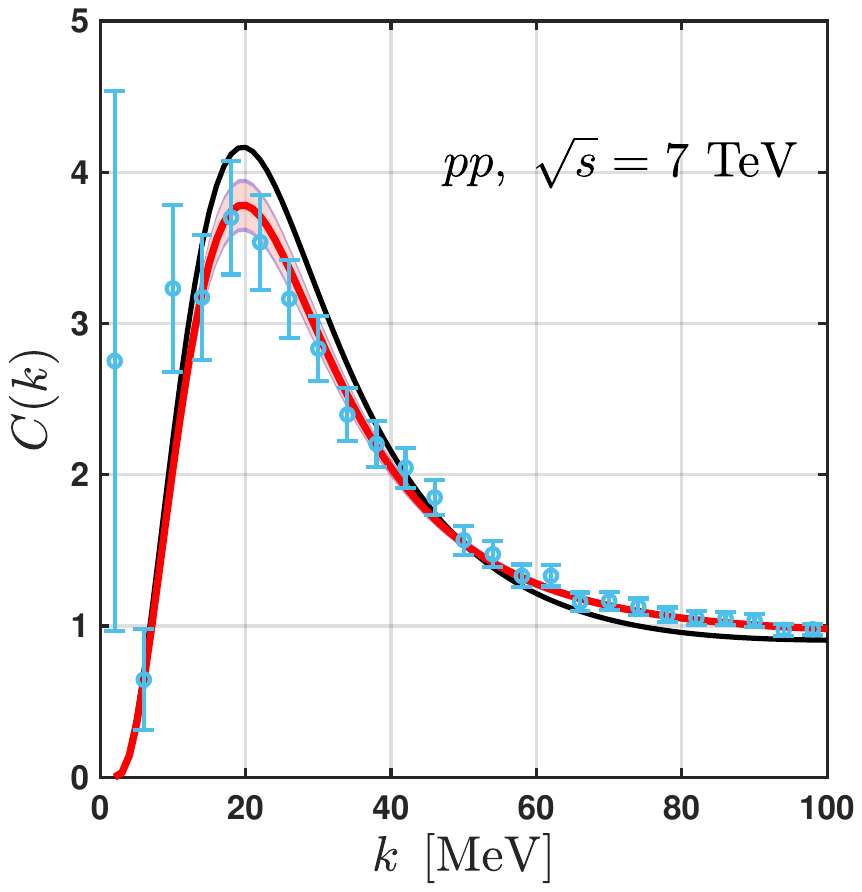}
        \par\nointerlineskip\vspace{1pt}
        {\small (b)\par}
    \end{minipage}\hspace{0.01\textwidth}%
    \begin{minipage}[b]{0.3\textwidth}
        \centering
        \includegraphics[trim={25mm 65mm 25mm 75mm},clip,width=\linewidth]{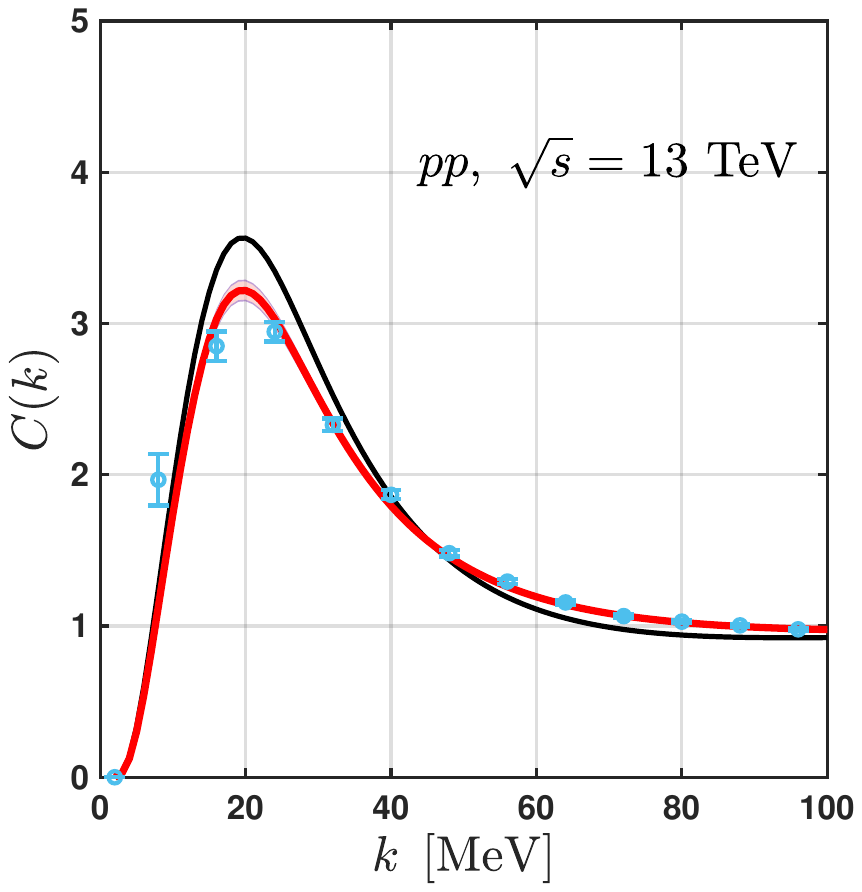}
        \par\nointerlineskip\vspace{1pt}
        {\small (c)\par}
    \end{minipage}

    \par\nointerlineskip\vspace{0.5mm}

    \begin{minipage}[b]{0.3\textwidth}
        \centering
        \includegraphics[trim={25mm 65mm 25mm 75mm},clip,width=\linewidth]{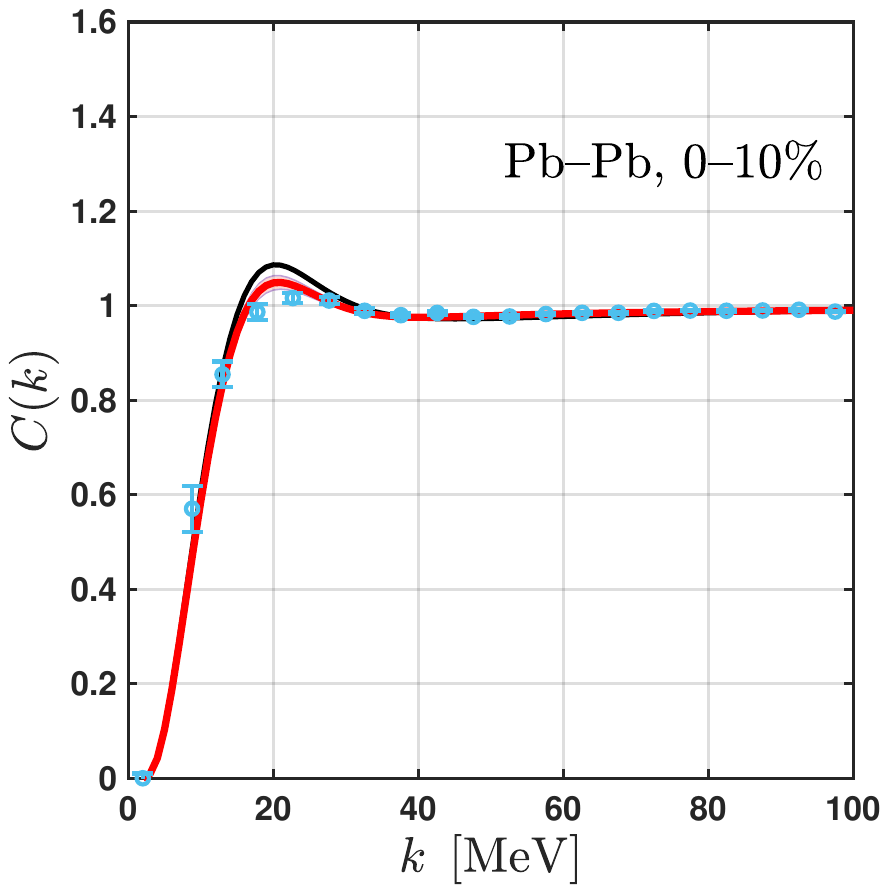}
        \par\nointerlineskip\vspace{1pt}
        {\small (d)\par}
    \end{minipage}\hspace{0.01\textwidth}%
    \begin{minipage}[b]{0.3\textwidth}
        \centering
        \includegraphics[trim={25mm 65mm 25mm 75mm},clip,width=\linewidth]{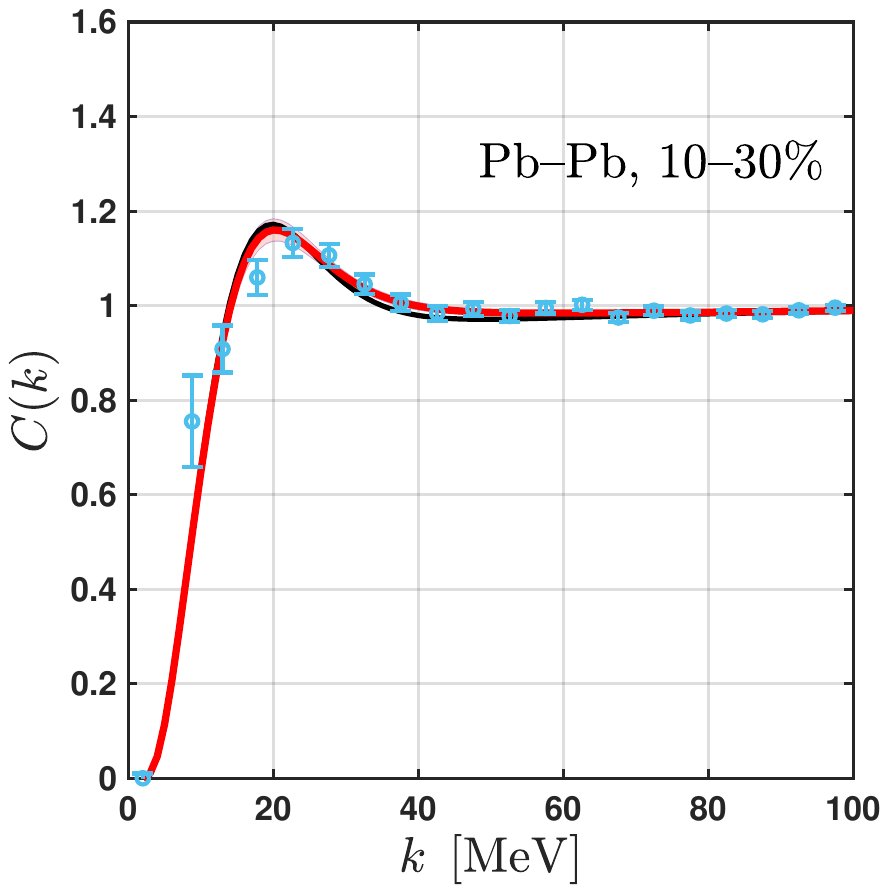}
        \par\nointerlineskip\vspace{1pt}
        {\small (e)\par}
    \end{minipage}\hspace{0.01\textwidth}%
    \begin{minipage}[b]{0.3\textwidth}
        \centering
        \includegraphics[trim={25mm 65mm 25mm 75mm},clip,width=\linewidth]{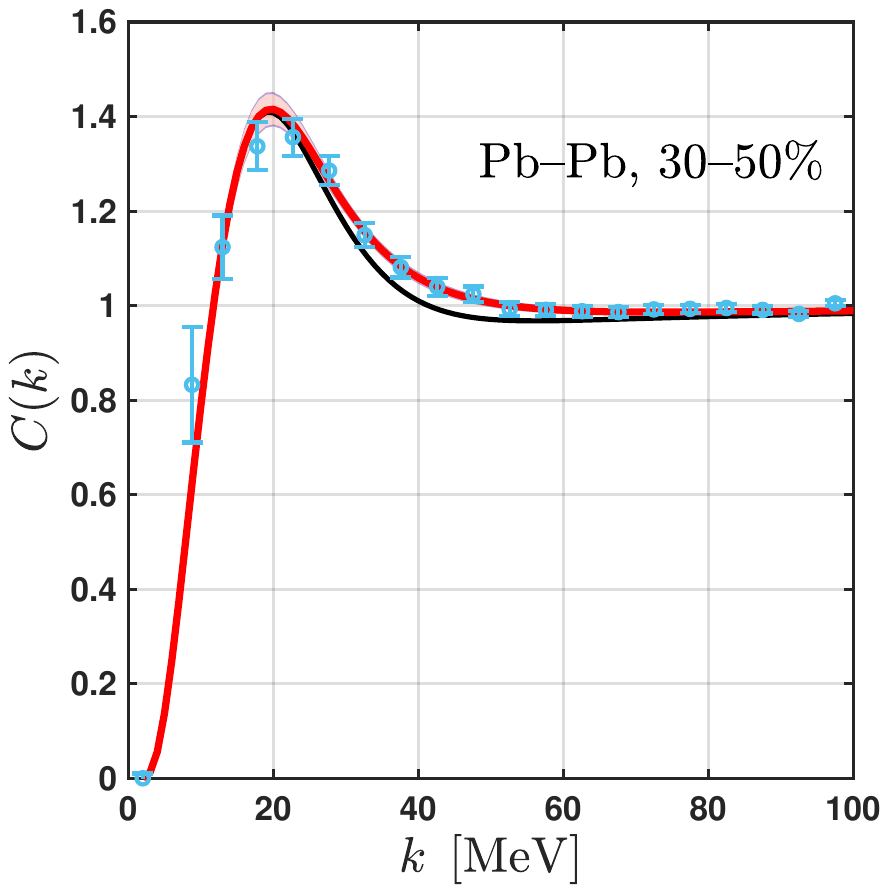}
        \par\nointerlineskip\vspace{1pt}
        {\small (f)\par}
    \end{minipage}
    \caption{ALICE p--p correlation functions in $pp$ collisions~\cite{Tomassini:2024mrc,ALICE:2018ysd,ALICE:2020ibs} and Pb--Pb collisions~\cite{ALICE:2025wuy} (cyan points with error bars). Red and black curves are obtained by KP refolding of the Reid93 reconstruction and the Gaussian reference, respectively, from the corresponding panel of Fig.~\ref{fig:source_evolution}.}
        \label{fig:correlation_comparison}
\end{figure*}

The comparison between collision systems reinforces this volume-based picture. The two rows of Fig.~\ref{fig:source_evolution} show that the Pb--Pb sources peak at larger separations and possess broader dominant components than their $pp$ counterparts, most prominently in central Pb--Pb events. This enlargement of the dominant emission scale is qualitatively distinct from an enhancement of the non-Gaussian tail: it signals the growth of the homogeneity region with the geometric size and lifetime of the created system~\cite{Lisa:2005dd,Csorgo:1995bi,Chapman:1994ax}. In Pb--Pb collisions, the larger overlap zone and the longer collective-expansion stage displace the typical emission points outward before kinetic freeze-out, an effect naturally strongest in central events, where the fireball is largest and longest-lived~\cite{ALICE:2025wuy,Kisiel:2006is}. Because the collision energy, event activity, and pair kinematics all differ between the two systems, this comparison characterizes the selected samples rather than isolating a pure nuclear-mass dependence.

The spatial structures identified above leave only modest imprints in momentum space. Fig.~\ref{fig:correlation_comparison} compares the CFs refolded from the reconstructed sources in Fig.~\ref{fig:source_evolution} with the ALICE data and with Gaussian-source reference calculations. The reconstructed sources reproduce the measured momentum dependence and improve the agreement with individual data points relative to the Gaussian references. This local improvement illustrates the flexibility gained by reconstructing the full radial profile rather than fitting a single Gaussian radius, with the regularization controlling noise-sensitive variations. At the same time, the sizable differences in source shape translate into only modest changes in the CFs. Physically, the KP integral acts as a low-pass filter on the source: over the measured momentum range, the squared wave function $\left|\Psi^{(-)}(r,k)\right|^2$ weights the small-$r$ region most strongly, whereas a broad large-$r$ tail contributes only a smooth, slowly varying background in $k$ that is readily absorbed by adjusting the effective Gaussian radius. Gaussian parametrizations therefore remain adequate at current experimental precision, consistent with representative ALICE analyses that incorporate sample-composition and background effects~\cite{ALICE:2018ysd,ALICE:2025wuy}. The improved local agreement and the practical adequacy of Gaussian correlation fits are thus complementary aspects of the same picture: the former resolves spatial structure, whereas the latter reflects the limited resolving power of the measured momentum window.

%% file: 4-Conclusion.tex
\section{Conclusions}

In summary, we have reconstructed effective p--p emission sources directly from ALICE correlation data by solving the KP inverse problem with Tikhonov regularization, without imposing a prescribed analytic source shape.  A single reconstruction prescription, applied uniformly to all data sets, maps the source evolution with collision energy, system, and centrality. In $pp$ collisions, the sources broaden systematically with increasing $\sqrt{s}$, reflecting a redistribution of emission strength from a primordial core toward a resonance-fed halo; in Pb--Pb collisions, the sources exhibit larger characteristic separations, signaling the growth of the homogeneity region with the size and lifetime of the fireball. The centrality evolution admits a coherent core--corona interpretation: the most central source is nearly Gaussian, whereas toward peripheral collisions the dominant component contracts and the relative non-Gaussian tail becomes increasingly pronounced, as resonance-decay products gain weight against the shrinking core. The $7$~TeV p--p profile agrees qualitatively with the independent ANN reconstruction. The Pb--Pb profiles also agree qualitatively with EPOS4HQ after correction for pair dilution, including the shift of the source maximum toward smaller pair separations in more peripheral collisions.

The refolded CFs improve the description of individual data points relative to Gaussian references, yet Gaussian parametrizations remain adequate at current experimental precision, as the KP integral filters out detailed large-$r$ structure over the measured momentum window. Source reconstruction and Gaussian fitting thus play complementary roles: the former resolves spatial structure beyond a single effective radius, whereas the latter remains a practical tool for correlation-level analyses.  By showing that distinct radial profiles can describe the same measured correlations at current precision, this work provides a data-driven benchmark for source-shape systematics in future femtoscopic studies.

% As a stringent cross-channel test, the source reconstructed from $pp$ collisions at $\sqrt{s}=7$~TeV reproduces the measured low-momentum p--$\Lambda$ enhancement without any refitting, attesting to the universality of emission in small systems. By converting the emission source from an assumed input into a measured quantity and demonstrating its transferability across hadronic channels, 
% This work establishes a data-driven benchmark for source-shape uncertainties and lays a concrete foundation for the ``source-known'' extraction of poorly constrained hadron--hadron interactions---a prerequisite for turning femtoscopy into a precision probe of the strong interaction.

%% file: 5-Acknowledgments.tex
\section{Acknowledgments}

We thank Ting Wei for valuable discussions in mathematics.  Ming-Zhu Liu acknowledges support from the National Natural Science Foundation of China under Grants  No. W2543006, No.12622505, and No.12575086. Li-Sheng Geng is partly supported by the Fundamental and Interdisciplinary Disciplines Breakthrough Plan of the Ministry of Education of China-JYB2025XDXM204 and the National Natural Science Foundation of China under Grant No. W2543006 and No. 12435007. Zhi-Wei Liu acknowledges support from the National Natural Science Foundation of China under Grant No.12405133, and Shenzhen Science and Technology Program under Grant No.ZDSYS20230626091501002. Fu-Sheng Yu acknowledges support from the Scientific Research Innovation Capability Support Project for Young Faculty under Grant No. ZYGXQNJSKYCXNLZCXM-P2, and the Fundamental Research Funds for the Central Universities under No.~lzujbky-2023-stlt01, lzujbky-2024-oy02 and lzujbky-2025-eyt01.